\documentclass[conference]{IEEEtran}
\usepackage{amsmath,amssymb}
\usepackage{graphicx}
\usepackage{booktabs}
\usepackage{cite}
\usepackage{url}

\usepackage{microtype}
\usepackage{xcolor}
\usepackage{siunitx}
\newcommand{\lam}{\lambda}

\usepackage{etoolbox}
\makeatletter
\patchcmd{\abstract}{---}{: }{}{\PackageError{paper}{abstract patch failed}{}}
\patchcmd{\IEEEkeywords}{---}{: }{}{\PackageError{paper}{keywords patch failed}{}}
\makeatother

\usepackage[hidelinks]{hyperref}

\begin{document}
\bstctlcite{IEEEcontrol}

\title{Physics-Guided Machine Learning for Grid-Scale Prediction of Indian Summer Monsoon Rainfall}

\author{
\IEEEauthorblockN{Naimish Mani B}
\IEEEauthorblockA{\textit{Wayhike Technologies}\\
naimish@wayhike.com}
\and
\IEEEauthorblockN{James A. Baskaradas}
\IEEEauthorblockA{\textit{SASTRA University}\\
Thanjavur, India\\
jamesbaskaradas@ece.sastra.edu}
\and
\IEEEauthorblockN{Akhilesh Raja}
\IEEEauthorblockA{\textit{SASTRA University}\\
Thanjavur, India}
}

\maketitle

\begin{abstract}
Seasonal forecasts of Indian summer monsoon rainfall (ISMR) are usually issued for spatial averages, which can hide regional variability that matters for agriculture and water management. We test how well machine-learning models predict June--September (JJAS) rainfall at each of 4,964 $0.25^\circ$ cells of India Meteorological Department (IMD) gridded data from information available on 15~May: pre-monsoon ERA5 fields, 22 climate indices and MERRA-2 surface aerosol.

Various model configurations, from linear regression to vision transformers, are evaluated by leave-one-year-out cross-validation over 1980-2025 with every preprocessing step fitted inside the training fold, and 2026 is forecast retrospectively as an independent test year. A small vision transformer has an all-India anomaly correlation of 0.57 and a mean-squared-error skill score (MSSS) of $+0.32$.

A physics-guided loss term that penalises errors in the area-weighted regional total increases the all-India MSSS of a convolutional network from $+0.06$ to $+0.17$ (pre-specified one-sided test, $p=0.035$). We observed that aerosol predictors add no skill relative to a random-noise control. Skill is concentrated at large scales; at individual cells it is low (median $r=0.13$). Masking tests show that skill comes mainly from late-winter Indian Ocean sea-surface temperature and early-May moisture. The largest errors occur in years when El Ni\~no develops after May and in years dominated by intraseasonal break spells.
\end{abstract}

\begin{IEEEkeywords}
Indian summer monsoon, seasonal forecasting, vision transformer, physics-guided machine learning, leave-one-year-out validation, explainable AI, ENSO
\end{IEEEkeywords}

\section{Introduction}\label{sec:intro}

The summer monsoon delivers roughly three quarters of India's annual rainfall, and a severe drought still costs the economy between 2 and 5\,\% of GDP \cite{gadgil2006}. IMD issues its operational seasonal forecast in mid-April and updates it in late May. Both are expressed as a percentage of the long-period average. IMD has developed its statistical system over many years \cite{rajeevan2004,rajeevan2007}. Since 2021, this system has been used along with a multi-model ensemble of coupled models \cite{imd2026}, which includes the model developed under the Monsoon Mission \cite{rao2019}.

The monsoon can be predicted a season ahead mainly because of the El Ni\~no Southern Oscillation (ENSO) \cite{webster1992,webster1998,kumar1999}, the Indian Ocean Dipole (IOD) \cite{saji1999,ashok2001} and the Eurasian snow cover \cite{hahn1976}. There are two factors which limit this. The first is the spring predictability barrier, due to which the state of ENSO before May is a poor guide to its state in the summer \cite{torrence1998}. The second is the active and break spells within the season, which are largely unpredictable at seasonal lead times \cite{krishnamurthy2000,goswami2001,rajeevan2010}. Coupled dynamical models can forecast ENSO across the spring barrier, but their skill for the monsoon rainfall is modest \cite{pattanaik2010,kirtman2014}.

Neural networks were used early on to predict the all-India total \cite{sahai2000}, and later to predict the rainfall over the homogeneous regions \cite{saha2017}. Since then, deep learning has been used to forecast ENSO beyond the spring barrier \cite{ham2019}, and to produce skilful seasonal rainfall forecasts by training on climate model output \cite{gibson2021}. It has also matched dynamical systems at subseasonal ranges \cite{chen2024}, and has been combined with a dynamical core for climate simulation \cite{kochkov2024}. Patil et al. \cite{patil2025} used an ensemble of convolutional networks for long-lead forecasts of the monsoon rainfall. Other studies look at combining such models with physical knowledge \cite{karpatne2017,reichstein2019}, and at examining what the models learn \cite{mcgovern2019}.

From these studies, we note three problems which are common in this field. Firstly, most studies predict only the all-India total. Secondly, when the preprocessing is fitted on the full record of 40 to 50 years, information about the test year can leak into the training. Thirdly, the best of many models is often reported without correcting for the fact that it was picked from many. Apart from this, it has rarely been tested against a random noise control if the aerosol loading before the monsoon \cite{ramanathan2005,bollasina2011} affects the skill of the forecast.

This work aims to find out where, and at what spatial scales, machine learning models have skill on years they have not seen. We also check if more complex models improve the prediction at the grid scale, and if a physics-guided constraint improves the skill. Finally, we look at which predictors the models use, and why the forecasts fail in the most anomalous seasons. We use the forecasts from the North American Multi-Model Ensemble (NMME) as an independent benchmark.

\section{Data}\label{sec:data}

We take IMD's daily $0.25^\circ$ gridded rainfall \cite{pai2014} and add it up from 1~June to 30~September for each of the 4,964 land cells. We use the final gauge-based data for 1980 to 2025 and the real-time data for 2026. The all-India series obtained from this has a correlation of $r=0.96$ with the seasonal totals reported by IMD.

The pre-monsoon predictors come from ERA5 \cite{hersbach2020}. We take half-monthly means from 16~January to 15~May over \ang{15}S to \ang{45}N and \ang{50}E to \ang{110}E. Our main models use ten fields which have established links to the monsoon. These are sea surface temperature (SST), sea level pressure, 850\,hPa geopotential height, 850 and 200\,hPa zonal wind, column water vapour, soil moisture, 2\,m temperature, snow depth and moisture flux convergence (MFC). We average each field over three windows (16~January to the end of February, March to April, and 1 to 15~May) on a $2^\circ$ grid, which gives us 30 predictor maps.

We also use 22 climate indices, which describe ENSO, the IOD, the extratropical modes, the Atlantic SST and the snow cover. For each index, we take the last value published before 15~May, the 3-month mean and the 3-month change. This gives us 66 features. The half-monthly surface $\mathrm{PM}_{2.5}$ and $\mathrm{PM}_{10}$ come from MERRA-2 \cite{gelaro2017,gmao2015}. We make use of $k$-means clustering \cite{lloyd1982} on the terrain \cite{farr2007}, land cover \cite{zanaga2021} and climate class \cite{beck2018} to group the cells into seven land-use zones.

For comparison, we use the NMME forecasts initialised in May \cite{kirtman2014} and the operational forecasts from IMD \cite{imd2026}. We assess the skill at individual grid cells, land-use zones, regional boxes, IMD's homogeneous regions and the whole of India. In the rest of this paper, a \emph{box} refers to one of five latitude and longitude rectangles. Four of these approximate the IMD regions, and the fifth is the Monsoon Core box defined in Sec.~\ref{sec:methods}. An \emph{official region} refers to one of IMD's four homogeneous regions.

\section{Methods}\label{sec:methods}

\subsection{Forecast protocol}
All our hindcasts are generated with data available onthe  15th of May. We follow leave-one-year-out cross-validation, in which each year from 1980 to 2025 is forecast by a model trained on the remaining 45 years. The climatology and trend, the detrending and standardisation of the predictors, the target EOFs, the predictor screening and the NMME anomalies are all fitted only on the training years of each fold. To check for leakage, we replaced the data of the held-out year with random values and looked at the forecasts for all the other years. We made eight such tests, and none of the other forecasts changed.

The 2026 season is forecast once, by models trained on all remaining 46 years. It was not used in the training or in any of the fitted preprocessing. However, our models were developed after the 2026 season, and so this forecast is retrospective and not real time. We verify all the forecasts against the same gridded observations, including those from IMD and NMME.

\subsection{Target representation}
Let $R_{y,i}$ be the JJAS rainfall in year $y$ at cell $i$. We first take the square root, $z_{y,i}=\sqrt{R_{y,i}}$, to reduce the skewness. We then fit a LOESS climatology $c_{y,i}$ \cite{cleveland1979} with a 30-year half-width on the training years, and subtract it to get the anomalies $a_{y,i}=z_{y,i}-c_{y,i}$. Next, we use an area-weighted EOF analysis \cite{hannachi2007} to compress the training anomalies into $K=6$ spatial patterns $\mathbf{e}_k$, with principal component (PC) scores $p_{y,k}$. Together, these explain 48\,\% of the variance. The map models predict these six scores. To get back a forecast map, we use $S=200$ sampled scores $\hat p^{(s)}_{y,k}$ and truncation residuals $\boldsymbol\varepsilon^{(s)}$ drawn from the training years:
\begin{equation}
\hat R_{y,i} = \frac{1}{S}\sum_{s=1}^{S}\Big[\max\Big(0,\, c_{y,i}+\sum_{k=1}^{K}\hat p^{(s)}_{y,k}e_{k,i}+\varepsilon^{(s)}_{i}\Big)\Big]^2 .
\label{eq:recon}
\end{equation}
For the deterministic models, the sampled scores follow a Gaussian around the prediction, with the standard deviation that each PC has over the training years. Probabilistic models such as the Bayesian network give their own samples. The regional forecasts are area-weighted totals of the map ($w_i\propto\cos\varphi_i$), and are expressed as percentage departures $D_y$ from a linear trend climatology fitted inside the fold.

\subsection{Models}
We evaluated 42 model configurations and an equal-weight mean of the models. This took 1,167 runs over all-India, four regional boxes and seven land-use zones, with two definitions of the target (the square root LOESS target given above, and a linear trend in millimetres). We start with linear, principal component and Bayesian regression, Gaussian processes and analogues, and move on to Random Forest and XGBoost. After this, we use spatial deep learning models, which are convolutional networks, ConvLSTM \cite{shi2015}, U-Net \cite{ronneberger2015}, vision transformers, diffusion models and self-supervised masked autoencoders. The following three models are the most important for our results.

\begin{figure*}[t]
\centering
\includegraphics[width=\textwidth]{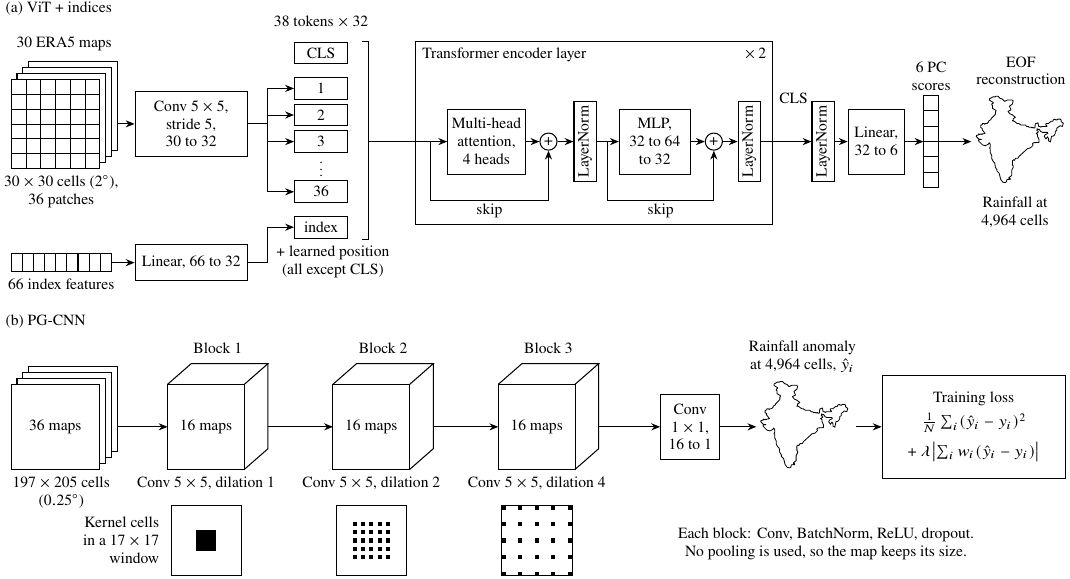}
\caption{Model architectures. (a) ViT + indices. The ERA5 maps and the index features are converted to tokens, and the forecast is read from the class token (CLS). Dropout is not shown. (b) PG-CNN. The squares below the blocks show which cells each kernel reads. $\hat y_i$, $y_i$, $w_i$ and $\lam$ are defined in \eqref{eq:loss}.}
\label{fig:architecture}
\end{figure*}

\emph{ViT + indices:} This model is based on the vision transformer \cite{dosovitskiy2021}, and is shown in Fig.~\ref{fig:architecture}(a). A convolution with a stride of 5 divides the 30 ERA5 maps ($30\times30$ cells) into 36 patches of $10^\circ\times10^\circ$, and each patch is embedded in 32 dimensions. The 66 index features form one more token. Along with a class token, this gives us 38 tokens, which pass through two transformer layers \cite{vaswani2017} (four heads, feed-forward width of 64, dropout of 0.3). A linear head then predicts the six PC scores. We kept the network small, with only 44,742 parameters, because each fold has just 45 training years. We train it for 200 epochs using AdamW \cite{loshchilov2019} with Gaussian noise added to the inputs, and take the average of four seeds.

\emph{Bayesian neural network (BNN):} This is a Bayes-by-backprop network \cite{blundell2015} with 16 hidden units. It uses the 12 predictors which are ranked highest by the screening inside each fold.

\emph{Physics-guided CNN (PG-CNN):} This is a fully convolutional network which predicts the $0.25^\circ$ anomaly map directly, without the EOF compression (Fig.~\ref{fig:architecture}(b)). It has 36 input channels. These contain eleven ERA5 fields along with MERRA-2 $\mathrm{PM}_{2.5}$ and $\mathrm{PM}_{10}$ for March to April and 1 to 15~May, interpolated to $0.25^\circ$, together with six index channels, two Somali jet channels and two position channels. Three dilated $5\times5$ convolution blocks give it a receptive field of about $7^\circ$ (27,361 parameters). The loss function adds a regional consistency term to the error at each cell:
\begin{equation}
\mathcal L=\frac1N\sum_{i=1}^{N}(\hat y_i-y_i)^2+\lam\,\Big|\sum_{i=1}^{N}w_i(\hat y_i-y_i)\Big|,\quad \sum_i w_i=1,
\label{eq:loss}
\end{equation}
where $y_i$ is the standardised anomaly of cell $i$ and $w_i$ are the area weights. An individual cell is dominated by local noise, whereas the regional total carries the large-scale signal. The second term makes the network pay more attention to this signal. We call this constraint physics-guided in the sense of theory-guided data science \cite{karpatne2017}, since it is based on the physical expectation that the predictable part of the season lies in the large-scale monsoon circulation and not in the local convection. However, it is a statistical constraint and not a conservation law. By setting $\lam=0$, we get the same network without the constraint. We tested $\lam\in\{0,0.3,1,3,10\}$ on the Monsoon Core box (\ang{18}N to \ang{28}N, \ang{69}E to \ang{89}E) and $\lam\in\{0,1,3\}$ elsewhere. We decided in advance to compare $\lam=1$ with $\lam=0$.

\subsection{Verification and explanation}
We measure the skill using the anomaly correlation $r$ and the MSSS against climatology \cite{murphy1988}, which is given by
\begin{equation}
\mathrm{MSSS}=1-\sum_y(\hat D_y-D_y)^2\Big/\sum_y D_y^2 ,
\label{eq:msss}
\end{equation}
where $D_y$ is the observed departure from the climatology fitted inside the fold. With this definition, climatology has a score of zero. We also report the RMSE, CRPSS \cite{hersbach2000}, tercile RPSS \cite{weigel2007} and ROC area \cite{mason2002}. A forecast with a correlation of $r$ has its lowest mean squared error when its standard deviation is $r$ times the observed one \cite{murphy1988}. A forecast with $r<1$ should therefore vary less than the observations.

To check if one forecast is better than another, we use a paired bootstrap over the years \cite{efron1993,delsole2014}, and report 90\,\% intervals and one-sided $p$-values. Since we pick the best all-India model from many, we apply a Bonferroni correction over all 135 all-India runs to its correlation \cite{wilks2011}. To find out which inputs the ViT uses, we set one group of inputs at a time to its training-year mean in the held-out years \cite{zeiler2014}, and note the change in MSSS. For the PG-CNN, we use gradient saliency \cite{simonyan2014}.

\section{Results}\label{sec:results}

\subsection{All-India skill and comparison with IMD}
\begin{figure*}[t]
\centering
\includegraphics[width=0.75\textwidth]{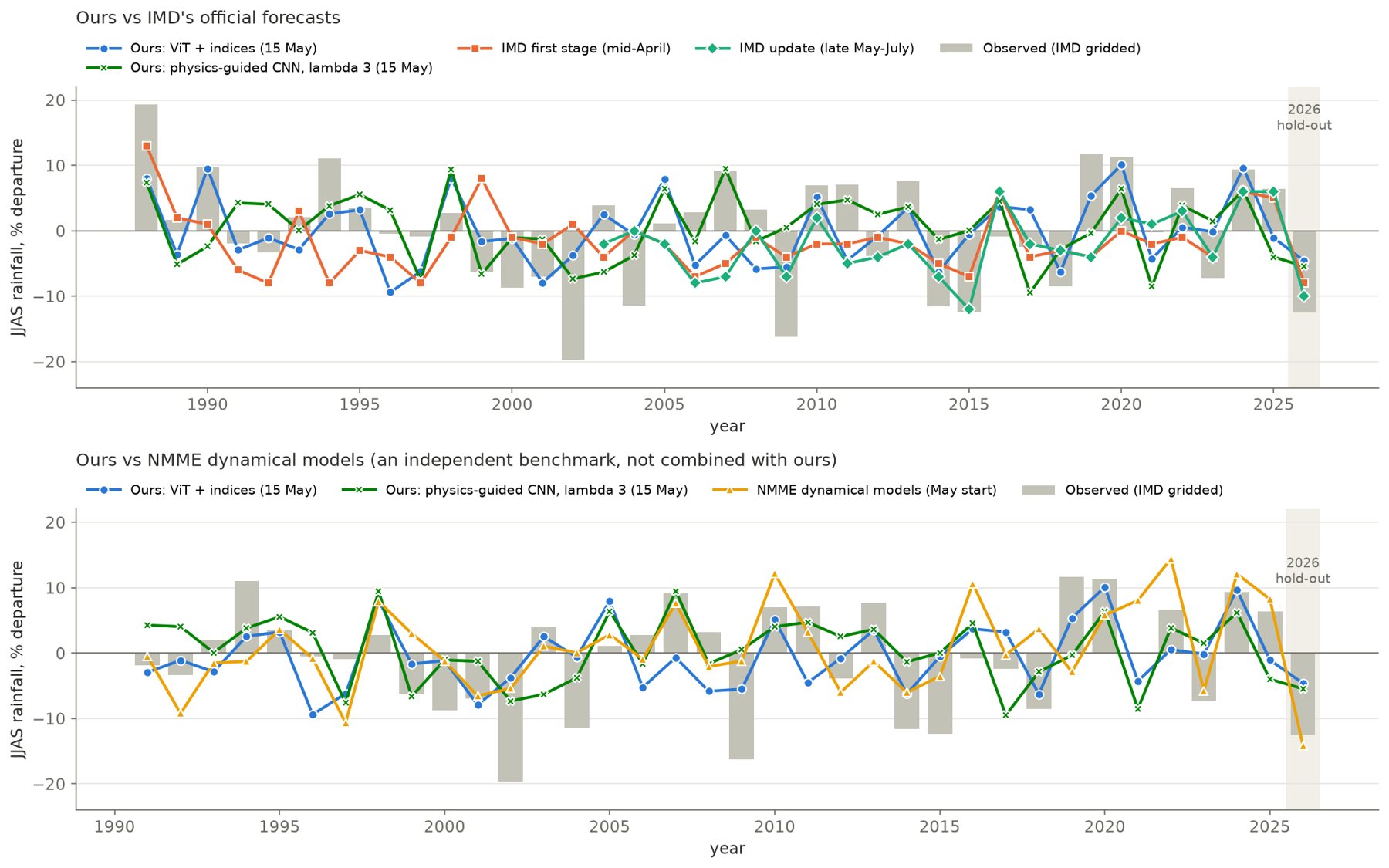}
\caption{All-India JJAS rainfall departures, 1988 to 2026 (grey bars: observed). Top: ViT + indices and PG-CNN ($\lam=3$) compared with IMD's first-stage and update forecasts. Bottom: our forecasts along with NMME, which is shown as an independent benchmark. All the systems underestimate the 2002 and 2009 droughts. The 2026 forecasts are retrospective for our models, and real time for IMD and NMME.}
\label{fig:forecasts}
\end{figure*}

We compare our cross-validated all-India forecasts with IMD's operational forecasts in Table~\ref{tab:allindia} and Fig.~\ref{fig:forecasts}. This is done over 1988 to 2025, which are the 38 years for which IMD's first-stage forecast is available. Since 2003, this forecast has been issued in mid-April. Before that, it was a single quantitative forecast issued in late May \cite{rajeevan2004}, which is after our issue date. IMD's forecasts were issued in real time, whereas ours are hindcasts made with the full record available for developing the models. We use the IMD forecasts as a reference, and the comparison should be read with this difference in mind.

The ViT + indices model has $r=0.57$ and $\mathrm{MSSS}=+0.32$, and gets the sign of the anomaly right in 76\,\% of the years. Its RMSE is 20\,\% lower than that of IMD's first-stage forecast (6.96 against 8.73 percentage points, 90\,\% interval of 6 to 32\,\%, $p=0.016$). Its mean absolute error is 20\,\% lower and its mean squared error is 36\,\% lower. If we take only 2003 to 2025, when the first stage was issued in April, the reduction in RMSE is 15\,\% and is not significant (90\,\% interval of -5 to 30\,\%). IMD's update is issued between late May and July, and so has more information than our forecast. Our RMSE over 2003 to 2025 is 10\,\% lower than that of the update, but this difference is not significant. Since 2014, the two have a similar correlation (0.68 for IMD and 0.72 for the ViT).

As the ViT was selected from many runs, we made three checks for selection bias. Firstly, its correlation remains significant after a Bonferroni correction over all 135 all-India runs ($p=0.004$). We did not correct the comparison with IMD in this way. Secondly, the equal-weight mean of all the models, which does not involve any selection, has a similar skill ($r=0.58$, $\mathrm{MSSS}=+0.31$, RMSE of 7.0). Thirdly, the skill is similar in both halves of the record ($r=0.60$ in 1980 to 2002 and 0.53 in 2003 to 2025).

The probabilistic forecasts from the ViT also have positive skill (CRPSS of $+0.18$, RPSS of $+0.23$, and ROC area of 0.73 for deficit seasons and 0.85 for excess seasons). Models with more inputs or more parameters did worse. Over 1980 to 2025, a ViT using 36 variables in eight half-month periods had an MSSS of $+0.09$, and the pretrained masked autoencoder encoders had $+0.08$. We attribute this to the small sample of 45 training years in each fold.

\begin{table}[t]
\centering
\caption{All-India JJAS departure verification over 1988 to 2025 (2003 to 2025 for the IMD update), scored against IMD gridded observations. IMD's first stage was issued in mid-April from 2003, and as a single quantitative late-May forecast in 1988 to 2002. RMSE is in percentage points. Sign is the fraction of years with the correct anomaly sign. The PG-CNN values differ from Sec.~\ref{sec:physics}, which uses 1980 to 2025.}
\label{tab:allindia}
\footnotesize
\setlength{\tabcolsep}{3.5pt}
\begin{tabular}{@{}lcccccc@{}}
\toprule
Forecast & Issued & $n$ & $r$ & MSSS & RMSE & Sign \\
\midrule
Climatology & & 38 & 0.00 & 0.00 & 8.5 & \\
IMD first stage & Apr/May & 38 & 0.25 & $-0.06$ & 8.7 & 53\,\% \\
IMD update & May to Jul & 23 & 0.45 & $+0.10$ & 7.7 & 52\,\% \\
\midrule
ViT + indices & 15 May & 38 & \textbf{0.57} & $\mathbf{+0.32}$ & \textbf{7.0} & 76\,\% \\
BNN & 15 May & 38 & 0.55 & $+0.31$ & 7.0 & 66\,\% \\
ViT, ERA5 only & 15 May & 38 & 0.54 & $+0.28$ & 7.2 & 74\,\% \\
PG-CNN, $\lam=1$ & 15 May & 38 & 0.49 & $+0.22$ & 7.5 & 66\,\% \\
PG-CNN, $\lam=3$ & 15 May & 38 & 0.45 & $+0.18$ & 7.7 & 61\,\% \\
Equal-weight mean & 15 May & 38 & 0.58 & $+0.31$ & 7.0 & 71\,\% \\
\bottomrule
\end{tabular}
\end{table}

\subsection{Effect of the physics-guided loss}\label{sec:physics}
\begin{figure}[t]
\centering
\includegraphics[width=0.74\columnwidth]{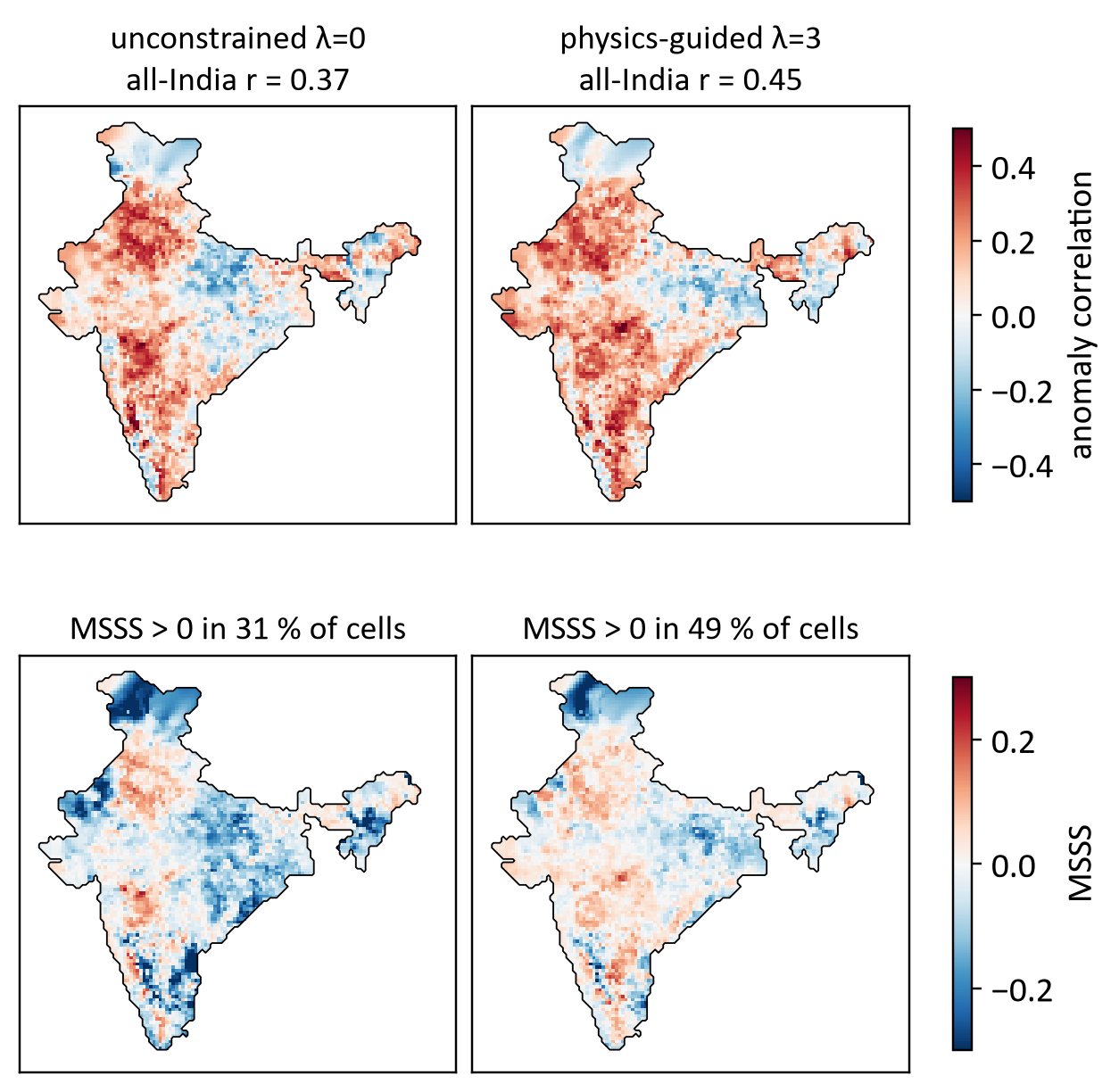}
\caption{Grid-cell skill of the PG-CNN without ($\lam=0$) and with ($\lam=3$) the physics-guided constraint, 1980 to 2025. Top: anomaly correlation. Bottom: MSSS at each cell, where red indicates positive skill relative to climatology.}
\label{fig:physics}
\end{figure}

Over 1980 to 2025, the regional consistency term in \eqref{eq:loss} increases the all-India MSSS of the PG-CNN from $+0.06$ ($\lam=0$) to $+0.17$ ($\lam=1$) and $+0.19$ ($\lam=3$). For $\lam=3$, the correlation increases from 0.37 to 0.45, and the share of grid cells that beat climatology increases from 31\,\% to 49\,\%, as seen in Fig.~\ref{fig:physics}. For $\lam=1$, these values are 0.44 and 45\,\%.

The comparison which we specified in advance, $\lam=1$ against $\lam=0$, gives $\Delta\mathrm{MSSS}=+0.11$ with a 90\,\% interval of [$+0.01$, $+0.22$] and a one-sided $p=0.035$ (Table~\ref{tab:physics}). Choosing $\lam=3$ after seeing the results gives $p=0.08$. The term increases the skill for all-India and the North-East box, and reduces it in the North-West box. It has no significant effect on the Monsoon Core box, where every model has a negative MSSS. At the cell level, the MSSS improves for all-India, the North-East and the South, with 90\,\% intervals above zero, and does not change in the North-West. We also tried the same term on a forecast made in the latent space of a rainfall autoencoder, where it raised the South Peninsula correlation from 0.12 to 0.51.

\begin{table}[t]
\centering
\caption{Effect of the physics-guided regional constraint (PG-CNN, $\lam=1$ relative to $\lam=0$, 1980 to 2025). We give the change in the MSSS of the regional total (90\,\% interval from a paired bootstrap over the years, one-sided $p$) and in the area-weighted mean cell MSSS. Equal weight means that every cell is standardised to unit variance in training.}
\label{tab:physics}
\footnotesize
\setlength{\tabcolsep}{3pt}
\begin{tabular}{@{}lccc@{}}
\toprule
Region & $\Delta$MSSS (total) & $p$ & $\Delta$ cell MSSS \\
\midrule
All-India & $+0.11$ [$+0.01$, $+0.22$] & 0.035 & $+0.033$ \\
All-India, equal weight & $+0.18$ [$+0.06$, $+0.32$] & 0.004 & $+0.027$ \\
North-East box & $+0.21$ [$+0.04$, $+0.42$] & 0.02 & $+0.16$ \\
South box & $+0.06$ [$-0.08$, $+0.22$] & 0.26 & $+0.10$ \\
North-West box & $-0.15$ [$-0.27$, $-0.02$] & 0.97 & $+0.01$ \\
\bottomrule
\end{tabular}
\end{table}

\subsection{Predictor sources and aerosol}
To test how much each data source contributes, we made 590 runs over nine combinations of predictors. MERRA-2 aerosol alone has a negative MSSS in most regions, which is similar to an input of the same shape filled with random noise. For the PG-CNN on the Monsoon Core box, the ERA5 fields do better than the climate indices ($\Delta\mathrm{MSSS}=+0.32$, $p=0.03$). Aerosol does no better than noise ($+0.03$, $p=0.40$), and adding aerosol to ERA5 lowers the skill ($-0.12$). In spite of this, gradient saliency assigns 10\,\% of the PG-CNN's sensitivity to aerosol (17\,\% to Ni\~no3.4, and 7\,\% each to MFC, snow and the Somali jet). From this, we can conclude that a high gradient sensitivity does not mean that an input has predictive value.

\subsection{Spatial scale and regional dependence}
The skill depends strongly on the spatial scale. At individual $0.25^\circ$ cells, the ViT is close to climatology (median $r=0.13$). When the rainfall is averaged over boxes of $1^\circ$, $2^\circ$ and $4^\circ$, the median correlation is 0.15, 0.17 and 0.19, and it is 0.57 for all of India. We also tried sets of scattered cells which have the same total area as a $3^\circ$ box. These have a median $r=0.46$, against 0.15 for compact $3^\circ$ boxes. This shows that the predictable part is a large-scale signal, and that most of the variability at the cell scale cannot be predicted.

Among the land-use zones (ViT, 1980 to 2025), the skill is highest in semi-arid cropland ($r=0.43$), tropical cropland (0.41) and the transition zone (0.39). It is lowest in the Gangetic Plain (0.14) and the High Himalaya ($-0.02$). We retrained every model with each cell standardised to unit variance, but this did not improve the skill near the borders. The low skill there is therefore not due to the area weighting.

We also scored the forecasts on the official regions over 2004 to 2025. IMD issued its regional forecasts between late May and early July, and so had more information than we did. The equal-weight mean of our models has a higher correlation in Central India ($r=0.45$ against 0.17 for IMD), the South Peninsula (0.54 against 0.22) and East and North-East India (0.24 against 0.10), and the IMD forecast has a higher correlation in the North-West (0.37 against 0.13).

Next, we compared a PG-CNN trained on all of India and cut to an official region with the same network trained on that region alone. The all-India network does better in the North-West ($r=0.32$ against 0.11), Central India (0.30 against 0.17) and the South Peninsula (0.36 against 0.27). East and North-East India is the exception (0.05 against 0.32). The other regional boxes share about half of their year-to-year variance with the all-India total, but the North-East box shares almost none. A model trained on all of India therefore does not give it any additional information.

\subsection{Input attribution}
\begin{figure*}[t]
\centering
\includegraphics[width=0.58\textwidth]{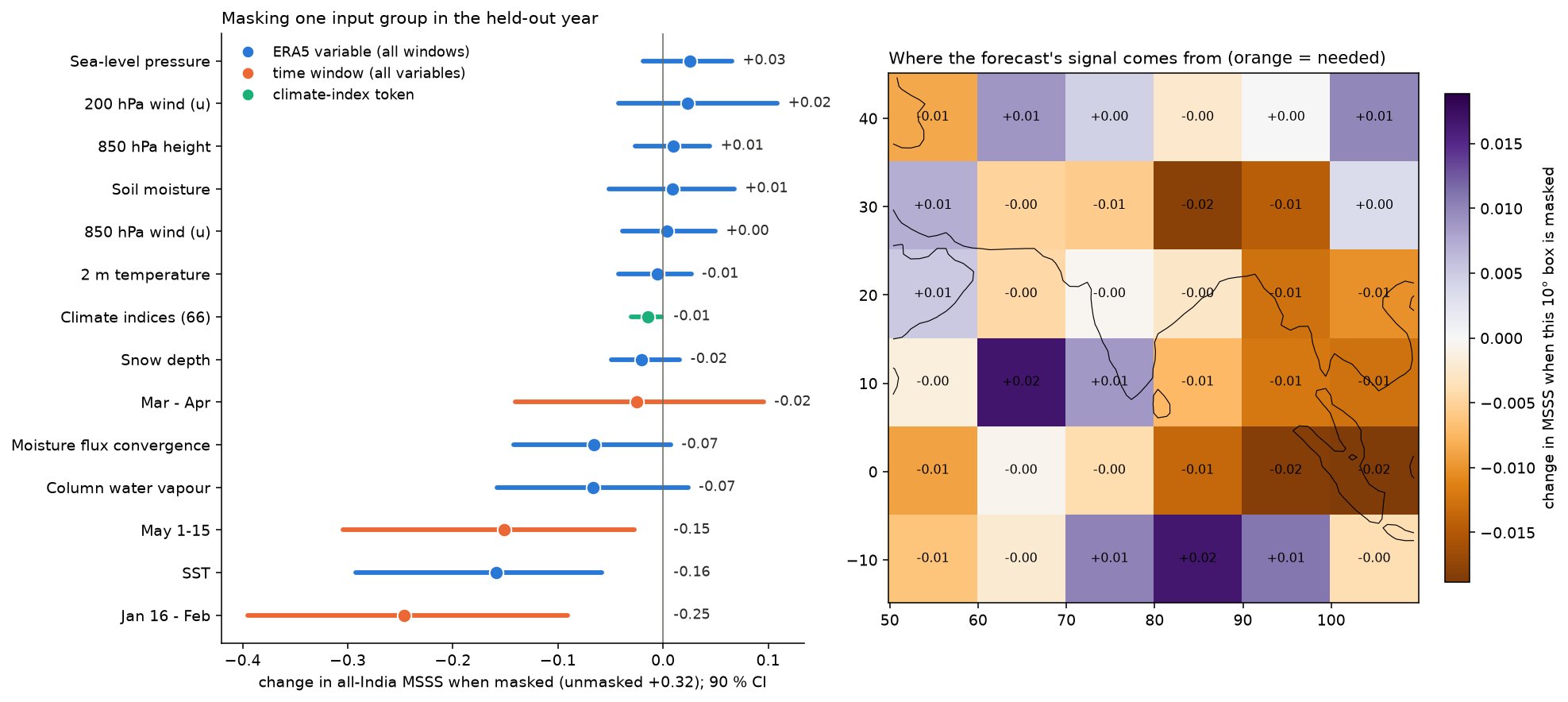}
\caption{Masking tests for the ViT (unmasked all-India $\mathrm{MSSS}=+0.32$, 1980 to 2025). Masking sets a group of inputs in the held-out year to its training-year mean. Left: $\Delta\mathrm{MSSS}$ with 90\,\% bootstrap intervals when masking each ERA5 variable (blue), time window (orange) or the climate index token (green). Right: $\Delta\mathrm{MSSS}$ when masking individual $10^\circ$ patches. Dark orange indicates a negative $\Delta\mathrm{MSSS}$, which means that the patch is informative.}
\label{fig:masking}
\end{figure*}

The results of the masking tests are given in Fig.~\ref{fig:masking}. Three groups of inputs cause a significant loss of skill in the ViT when they are masked. These are the January to February window ($\Delta\mathrm{MSSS}=-0.25$, 90\,\% interval of $-0.40$ to $-0.09$), SST in all windows ($-0.16$) and the 1 to 15~May window ($-0.15$). Masking column water vapour or MFC lowers the MSSS by 0.07 each, but both intervals include zero. Masking snow depth, any of the circulation fields or the climate index token changes the MSSS by less than 0.03. No single $10^\circ$ patch changes the MSSS by more than 0.02. The patches with the largest effect are over the equatorial eastern Indian Ocean, the Maritime Continent and the Tibetan Plateau.

The SST of the Indian Ocean in late winter is influenced by the ENSO event before it, through the atmospheric bridge and the Indian Ocean capacitor effect \cite{klein1999,xie2009}. The ViT may therefore be getting its ENSO information from the SST maps. This would explain why the index token adds very little, even though our predictor domain ends at $110^\circ$E.

We also checked the effect of the issue date. If we issue the forecast on 15~April, the skill drops to $r=0.41$ and $\mathrm{MSSS}=+0.10$ ($\Delta\mathrm{MSSS}=-0.23$, 90\,\% interval of $-0.41$ to $-0.05$). A forecast issued on 1~May has $r=0.34$. This is slightly lower than the value for 15~April, but the difference is within the sampling uncertainty. Along with the masking test, this shows that the data from the first half of May contributes a good part of the skill. Individual months are much harder to predict than the season as a whole ($r$ ranges from 0.04 in June to 0.32 in September).

\subsection{Anomalous seasons and the largest errors}
\begin{figure*}[t]
\centering
\includegraphics[width=0.72\textwidth]{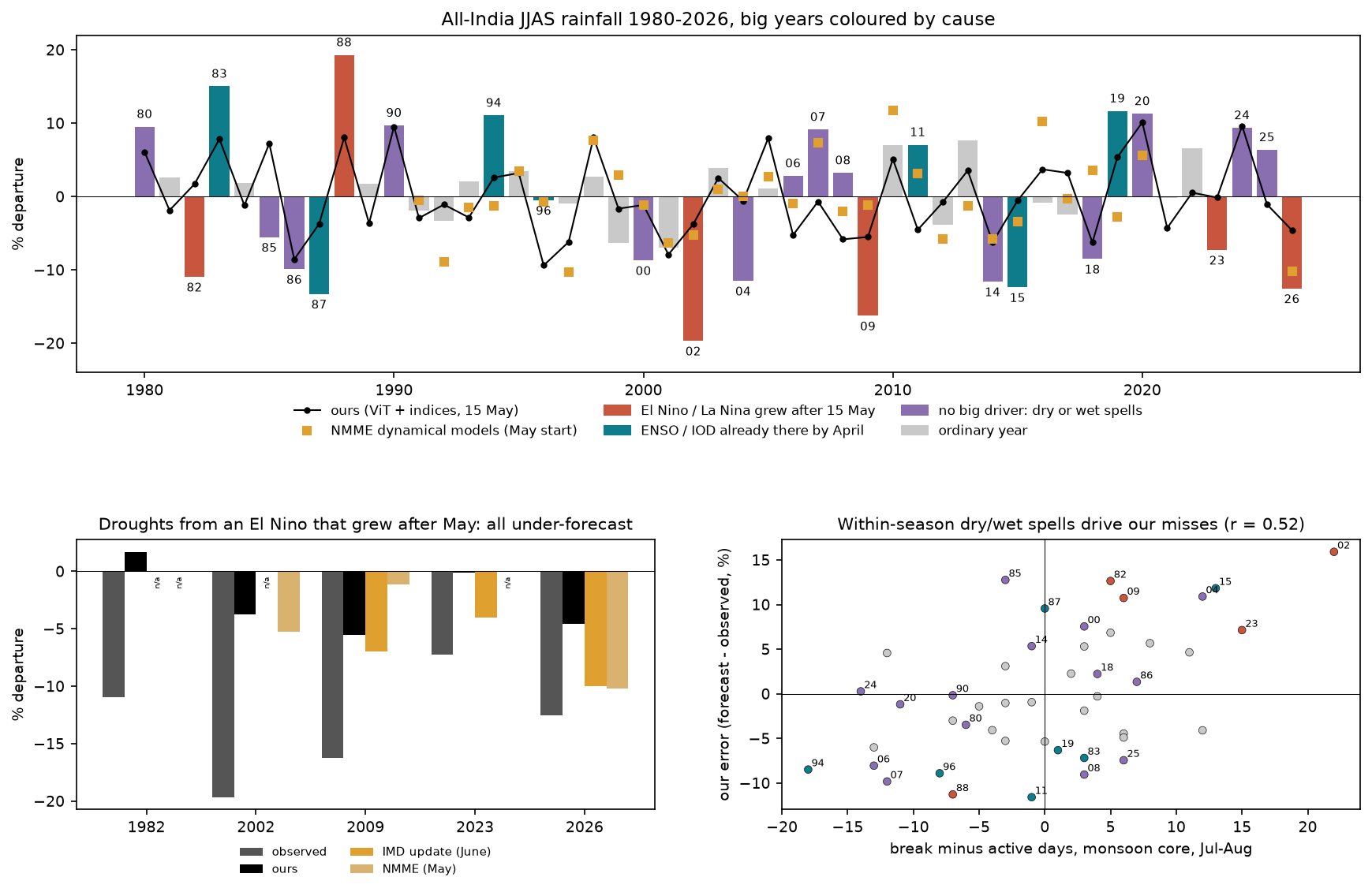}
\caption{Causes of the anomalous monsoon seasons. Top: observed all-India departures (bars, coloured by cause) along with the ViT forecast (line) and NMME (squares, from 1991). Bottom left: droughts in the years when El Ni\~no grew after May, all of which were underestimated. Bottom right: break days minus active days in July and August over the core monsoon zone against the error of the ViT forecast ($r=0.52$).}
\label{fig:anomalous}
\end{figure*}

We define a year as anomalous if the observed departure is at least 8\,\% in magnitude, or if the forecast error is at least 7 percentage points. There are 27 such years between 1980 and 2026, and they fall into three groups (Fig.~\ref{fig:anomalous}). In the first group, ENSO developed after 15~May. There are six such years, which are the droughts of 1982, 2002, 2009, 2023 and 2026 and the flood of 1988, and the mean absolute error is 10.9 percentage points. In the second group, ENSO or the IOD was already present by April (seven years, 9.1 percentage points). In the third group, there was no large-scale driver, and the anomaly came from spells within the season (14 years, 5.7 percentage points).

Over 1980 to 2025, the JJAS rainfall has a correlation of $-0.51$ with the JJAS Ni\~no3.4, but only $+0.02$ with the April Ni\~no3.4. This is consistent with the spring predictability barrier. Every El Ni\~no that grew after May led to a drought which the ViT underestimated. For example, it forecast $-4\,\%$ against an observed $-20\,\%$ in 2002, and $-6\,\%$ against $-16\,\%$ in 2009. The NMME forecast of the JJAS Ni\~no3.4, started in May, has a correlation of 0.83 with the observations over 1991 to 2020. In comparison, simply carrying forward the April value gives 0.40. We can conclude that the summer ENSO state can be predicted on 15~May from coupled initial conditions, but not from the inputs that we use.

We also counted the break days minus the active days in July and August over the core monsoon zone of \cite{rajeevan2010}, which is not the same as our Monsoon Core box. Across 1980 to 2025, this count explains 27\,\% of the variance of the ViT's error ($r=0.52$), against 3\,\% for the change in Ni\~no3.4 after April.

\subsection{Comparison with NMME and the 2026 test season}
Over 1991 to 2025, NMME reaches $r=0.48$ and $\mathrm{MSSS}=+0.12$ for the all-India rainfall. The ViT has 0.51 and $+0.25$. NMME has a slightly higher median correlation at the cells (0.15 against 0.13). It also has positive skill over the Gangetic Plain zone, where the ViT has none over these years ($r=0.42$ against $-0.01$). This is consistent with the ability of a coupled model to simulate the monsoon trough and the evolution of ENSO during the season.

We then tried giving NMME's summer forecasts to the ViT through an output layer initialised to zero. This gives a small but significant all-India gain over 1991 to 2025 (MSSS from $+0.25$ to $+0.29$, $p=0.016$). Over the full record of 1980 to 2025, in which NMME is missing for eleven years, the gain is $+0.013$ and is not significant ($p=0.17$). The skill at the cells and the size of the forecast droughts hardly change. Retraining the ViT on 1991 to 2025 with the NMME inputs did not help either. The network ignored the extra inputs, and losing the eleven years before 1991 lowered $r$ from 0.51 to 0.35. NMME does better than the ViT late in the season ($r=0.55$ against 0.27 for September), by which time the El Ni\~no events that start after May have grown.

The 2026 season was a drought ($-12.5\,\%$). Our forecasts for it are retrospective, whereas those from IMD and NMME were issued in real time. All the forecasts had the correct sign. IMD's first stage gave $-8\,\%$ \cite{imd2026apr} and its late-May update gave $-10\,\%$ \cite{imd2026may}, while NMME gave $-10$ to $-16\,\%$. The ViT gave $-4.6\,\%$ and the PG-CNN ($\lam=3$) gave $-5.5\,\%$, and so our models underestimated the deficit. The detrended Ni\~no3.4 rose from $+0.5\,^\circ$C in April to a JJAS mean of $+1.6\,^\circ$C. NMME forecast this increase ($+1.7\,^\circ$C), but it is not contained in our pre-May inputs.

\section{Discussion}\label{sec:discussion}

From the masking tests, the ablations and the NMME results, we can infer that the skill on 15~May comes from two sources. The first is the late winter SST of the tropical Indian Ocean, which is influenced by the ENSO event before it. The second is the build-up of moisture in early May. Both of these are consistent with known teleconnections, but such relationships can change over the decades \cite{kumar1999}.

About two thirds of the year-to-year variance is not explained by the pre-May inputs. Because of this, the forecasts with the lowest mean squared error are damped, and are smaller in size than the observed departures. We tried rescaling the ViT forecasts to the observed variance, with the scale factor fitted on the training years. The number of droughts detected (observed below $-10\,\%$, forecast below $-4\,\%$) increases from 2 to 4 out of 7. However, the number of false warnings (forecast below $-4\,\%$ in a year observed above $-4\,\%$) also increases from 6 to 9, and the MSSS drops from $+0.32$ to $+0.11$. To forecast the extreme years better, we need information on how ENSO develops after May, and rescaling does not provide this.

The physics-guided loss acts as a regulariser which depends on the scale. With 45 training years and nearly 5,000 cells, a network without the constraint can reduce its error at each cell by fitting the local noise. In the regional total, this noise averages out. By penalising the error in the total, we push the network towards the large-scale signal. This helps where the regional total is coherent, and hurts where the rainfall is dominated by local extremes.

Our result for aerosol does not contradict the evidence that aerosols affect the monsoon \cite{ramanathan2005,bollasina2011}. It only shows that the spring variations in the surface particulate concentration do not carry any seasonal information beyond what is already in ERA5.

\emph{Limitations:} Our record has only 46 years, which leaves wide uncertainty intervals. Even with the Bonferroni correction and the multi-model mean, some optimism from model selection may remain. The comparison with IMD uses the best of many models, although the mean of all the models has a similar RMSE. Leave-one-year-out validation can also bias the skill estimates \cite{barnston1993}, and leaving out blocks of several years would test this. Our 2026 forecast is retrospective. The ERA5 domain ends at $110^\circ$E, and so covers little of the Pacific. There are few rain gauges in the North-West and the Himalaya. The operational NMME models after 2021 are also different from the hindcast models of 1991 to 2020.

In subsequent works, we can extend the record back to 1901 (IMD) and 1940 (ERA5), pretrain the models on climate model ensembles \cite{ham2019}, and use a global predictor domain.

\section{Conclusion}\label{sec:conclusion}

In this work, we used machine learning to forecast the JJAS rainfall over India from the information available on 15~May. Under leave-one-year-out cross-validation, the all-India rainfall can be predicted with $r=0.57$ and $\mathrm{MSSS}=+0.32$.

The skill is highest at large scales, over the peninsula and over the cropland zones. There is little skill at individual grid cells, over the Gangetic Plain and the Himalaya, and for single months. With 45 training years, models with more inputs or parameters than a small transformer did worse. Adding a loss term which penalises the error in the regional total improves both the all-India skill and the skill at the cells, where the regional signal is coherent. Pre-monsoon aerosol does not add any skill. The largest errors occur when El Ni\~no develops after May, or when break spells dominate the season. To reduce them, we need information on how ENSO develops after the issue date.

\section*{Data and Code Availability}
\begingroup\sloppy
The code will be made available at \url{https://github.com/Naimish240/jjas-precipitation-forecasting-ismr}, along with the hindcasts and verification scores. The ERA5 fields, the climate indices and the MERRA-2 subset used in this work are archived on Zenodo at \url{https://doi.org/10.5281/zenodo.25442877}. The model weights will also be archived on Zenodo. The IMD rainfall is available from IMD Pune, ERA5 from the Copernicus Climate Data Store, MERRA-2 from NASA GES DISC and NMME from NOAA CPC.
\endgroup

\bibliographystyle{IEEEtran}
\bibliography{refs}

\end{document}